\documentclass[11pt,a4paper]{article}

\usepackage[T1]{fontenc}
\usepackage[utf8]{inputenc}
\usepackage{lmodern}
\usepackage[margin=25mm]{geometry}
\usepackage{microtype}
\usepackage{graphicx}
\usepackage{booktabs}
\usepackage{array}
\usepackage{caption}
\usepackage{enumitem}
\usepackage{amsmath}
\usepackage{amssymb}
\usepackage[hidelinks]{hyperref}

\graphicspath{{figures/}}
\setlist{noitemsep,topsep=3pt}

\title{Beyond Saturated Validation: Auditing File Format Shortcuts and External Transfer Gaps in Paediatric Pneumonia Classifiers}
\author{Muhammad Elias Muhammadi}
\date{December 2026}

\begin{document}
\maketitle
\begin{abstract}

\noindent\textbf{Background:} There is a well known public dataset of children chest x-rays for pneumonia detection by Kermany et al. with reported high accuracies. I have experimented with the dataset and evaluated the reliability of the results.

\noindent\textbf{Methods:} 5,824 non-duplicate images from the dataset were partitioned by patient. The test set provided by the authors was further divided into calibration set (310 images) for every decision after training and evaluation set (308 images) for final results. I compared 15 classical methods and 7 convolutional networks (five seeds each) on the dataset and on a version of the dataset where each image is re-saved with one JPEG quality. I examined the JPEG quantization tables of the images, changed the compression of individual images to observe the effect on the trained networks, examined calibration and conformal sets on out-of-sample data and evaluated the trained networks on 1,077 paediatric radiographs from VinDr-PCXR (Hanoi, Vietnam) without any changes.

\noindent\textbf{Results.} All normal images in the training set are stored with JPEG quality of 88 or above (1,299 of 1,340 at \textasciitilde{}95) and 3,718 of 3,850 pneumonia images at \textasciitilde{}75. All normal images in the test set are at \textasciitilde{}75 and the only high quality images are 38 pneumonia images. The classes in the training set can be distinguished by metadata with AUC 0.9996. However, the networks do not seem to rely on this information: re-saving an image with the quality of the other class changes the output probability by 0.001 on average and the difference between the two versions of an image at 256 px is a quarter of a grey level. The quality cannot be predicted from the penultimate features of an image by a linear method (AUC at most 0.52). Image size is also a distinguishing feature in the test set but not used by the networks (reducing the size of a normal image to pneumonia size decreases its log-odds). However, all experiments showed decrease in AUC for normal images when paired with pneumonia images by size (0.860 vs 0.942 for random subsets) indicating that this is a more difficult subset. The mean validation AUC for all networks on both versions of the data was 0.995 to 0.999 and gave poor ranking of the networks. The effect of the seed on the test AUC of the network can be as high as 7.6 points on the original images and 9.7 points on the re-encoded images. On the original images the contribution of the architecture to the variability of the results is only 28\%. An ensemble of three networks over five seeds achieved AUC 0.985±0.004 on the evaluation set (seed 0: 0.986, patient bootstrap 95\% confidence interval 0.972 to 0.996). The screening threshold for 95\% sensitivity achieved the goal on the evaluation set for 3 of 10 ensembles and for all 10 when the lower Wilson bound was required to be 95\% (close to the expected values of 0.51 and 0.96 from an order statistic argument). The same ensemble achieved AUC 0.722 (95\% confidence interval 0.677 to 0.766) on VinDr-PCXR with the screening threshold identifying 1 of 170 pneumonia cases. Higher AUC on the Kermany test set did not correlate with higher AUC on VinDr-PCXR (Spearman $\rho=-0.45$ for 35 runs on the original images and 0.07 for re-encoded images).

\noindent\textbf{Conclusions.} Not all shortcuts detected by a metadata based model are used by a CNN. The main issues with this dataset are the weak separation of models in the validation set, large variance due to seed choice comparable to the variation between models, lack of margin in threshold selection and lack of correlation between the internal test set and the performance of different models on another hospital. All code, notebooks and numbers in this paper are available in the repository.

\end{abstract}

\section{Introduction}

Kermany et al. published a collection of roughly 5,900 front view x-ray scans of children between one and five years old taken at Guangzhou Women and Children’s Medical Center and annotated either as normal or pneumonia~\cite{kermany2018cell,kermany2018data}. This small publicly available and already split dataset has been used by multiple papers reporting over 95\% accuracy. Some problems have been identified in adult chest x-rays in similar studies. For example, Zech et al.\ showed that their pneumonia detector could identify the originating hospital of an image and that the AUC could be increased by the variations in the disease prevalence across different hospitals~\cite{zech2018}. DeGrave et al.\ also reported in another study that their COVID-19 detectors were sensitive to non-anatomical cues, such as text and borders, and not anatomy~\cite{degrave2021}. These findings were summarised under the term “shortcut learning” by Geirhos et al., i.e. exploiting an easy-to-detect feature that correlates with the ground truth labels during training~\cite{geirhos2020} and that a high average AUC may mask serious problems in certain parts of the dataset by Oakden-Rayner et al.~\cite{oakdenrayner2020}.

The main goal of this work was originally to compare different classification methods but quickly turned into investigating the problem posed by the title. In the training set the compression level gives away the label, which I initially thought might explain the saturation of the validation performance. However, checking this hypothesis proved incorrect. Rather than proposing novel approaches, this paper presents various experiments performed on one dataset and validated on another along with their outcomes:

\begin{itemize}
\item a simple baseline based solely on metadata applied both to the training set and the test set inspired by the results of Vangala et al.~\cite{vangala2026} and analysis of the jpeg quantisation tables revealing the relevant feature and its inversion in the test set;
\item two straightforward experiments to verify if the learned models actually exploit this feature: changing compression of individual images and re-training all models using images re-compressed to a fixed quality;
\item an equivalent experiment with log odds values, probing the learned representations with linear functions and a comparable-size experiment involving modification of image dimensions to distinguish between a feature exploited by the model and one simply indicating a difficult subset of examples;
\item five random seeds per model allowing for comparison of inter-model variance against intra-model variance;
\item splitting the test set into two halves for calibration and evaluation purposes including selection of decision thresholds, temperatures and conformal sets on the former and verifying them on the latter with a statistical model predicting the probability that a threshold selected on 310 samples will achieve the desired success rate on the subsequent 308;
\item evaluation of all 70 models on an independent test set consisting of paediatric x-rays from Vietnam demonstrating that the test set does not provide correct ordering of the models for a different hospital.
\end{itemize}

\section{Related work}

Roberts et al. examined more than 2,000 papers about imaging of COVID-19. After careful inspection of 62 of these papers, they concluded that none had potential clinical utility due to various problems such as lack of external testing, ambiguous partitioning and duplicate information~\cite{roberts2021}. In another paper, Varoquaux and Cheplygina discuss the problem of small test sets and reuse of the same datasets leading to unreliable results when reporting performance improvements in medical imaging~\cite{varoquaux2022}. Current recommendations require providing confidence intervals, patient level splitting and details about threshold selection~\cite{mongan2020,collins2024}.

It is informally known that for the current dataset there is a difference in sizes between pneumonia and normal images. From publicly available code repositories it is evident that using just image size as feature provides good prediction of the class. This was quantified by Vangala et al. who showed that a classifier based purely on file attributes without looking at the actual image achieves a balanced accuracy of 0.992 within the train pool and 0.496 on the test split provided by the authors~\cite{vangala2026}. They also mention issues with poor generalization of calibration/thresholds learned on the validation data. This is the point where my analysis begins. My contribution is to identify the specific attribute, its directionality if present, effect on trained neural network models and implications for model selection across 70 runs and an external dataset. Nazim-E-Alam has recently evaluated a DenseNet ensemble model trained on Kermany dataset for paediatric x-rays from Bangladesh and Vietnam showing a drop in internal AUC from 0.976 to 0.798 and 0.742 respectively and sensitivity values of 6.2\% and 0\% respectively using a fixed threshold from the source~\cite{nazim2026}. Here I reproduce the experiment with my models on Vietnam dataset and additionally address the issue of ordering of models on internal test split for external test split which cannot be answered with a single model.

\section{Data and methods}

\subsection{Data and splits}

There are 5,856 images in total in the dataset. There are 32 exact duplicates (i.e., 30 unique images stored multiple times) which have been removed making a total count of 5,824 images. Patient ID can be extracted from filenames. Since it appears that some IDs may occur both in the training and test directory for likely different patients, patient IDs were separated between the test folder and other directories. Near duplicate images (duplicate resaves/resized versions of same image) have been combined together resulting in a total of 3,287 patient groups. 63.4\% of images belong to a group with more than one image. All partitions have been done in terms of patient groups. The test folder provided officially (containing 618 images) has been further divided according to patients into calibration and evaluation parts (see Table 1). The validation folder contains only 16 images which have been combined with the training folder and a validation set comprising 15\% of patient groups has been randomly sampled from this combination. None of the model selection/temperature/threshold parameters have used the evaluation part. However, the diagnostic experiments discussed in Sections 4.2, 4.7, 4.8 and 4.10 did use this part and hence it has been looked at more than once.

\begin{table}[ht]
\centering
\caption{Split used in this study.}
\label{tab:splits}
\small
\begin{tabular}{lrrrp{5.0cm}}
\toprule
split & images & patients & pneumonia & used for \\
\midrule
train & 4,452 & 2,453 & 74.0\% & fitting \\
validation & 754 & 408 & 74.5\% & early stopping \\
test: calibration part & 310 & 213 & 62.9\% & ensemble choice, temperature, thresholds, conformal sets \\
test: evaluation part & 308 & 213 & 62.3\% & reported metrics and diagnostic tests \\
\bottomrule
\end{tabular}
\end{table}

\subsection{File audit}

For all images I extracted the following information: width, height, megapixels, aspect ratio, color mode, file size, file size per pixel, luminance quantisation table and presence of DPI tag. The quantisation table $q$ of a jpeg file is computed by libjpeg as $S/100$ times the default luminance quantisation table $b$ of Annex K where $S=5000/Q$ if $Q<50$ and $S=200-2Q$ otherwise. Given $\hat S = \tfrac{100}{64}\sum_{k=1}^{64} q_k / b_k$ the estimated quality is given by the inverse function
\begin{equation}
  \hat Q =
  \begin{cases}
    (200 - \hat S)/2, & \hat S \le 100,\\
    5000/\hat S, & \hat S > 100.
  \end{cases}
  \label{eq:quality}
\end{equation}

Since the values in $q$ are rounded to integer values (and bounded by 1) the value of $\hat Q$ will be close but not equal to the real value (the 95.2 and 74.7 below are most likely files saved with quality 95 and 75 respectively). A logistic regression and a random forest model were trained using the seven original features, evaluated using patient grouped five fold cross validation on the pool dataset and finally retrained on the full pool dataset and evaluated on both test datasets.

\subsection{Models and training}

Classical models (naive bayes, decision tree, k-NN, logistic regression, linear and RBF SVMs, random forest, extra trees, XGBoost and a MLP as well as a tuned RBF SVM) were trained using HOG, LBP and intensity histogram features at 64 px. Four additional models were trained using features from a frozen ImageNet DenseNet-121. Convolutional models were a small CNN and ResNet-18 trained from scratch and ImageNet initialised ResNet-18, DenseNet-121, EfficientNet-B0 and ConvNeXt-Tiny~\cite{he2016,huang2017,tan2019,liu2022} as well as ConvNeXt-Tiny with hyperparameters optimised using a 16 trial optuna search~\cite{akiba2019}. Images were converted to greyscale (for JPEGs at reduced scale directly from the DCT coefficients) and resized to 256 px ignoring aspect ratio. The networks were fed with 224 px cropped images and trained using AdamW optimizer with linear warmup and cosine scheduler, label smoothing of 0.1, class weights, bfloat16 mixed precision and gradient clipping. For transfer learning models only the head was trained for 3 epochs followed by training the entire network for up to 15 epochs. For networks trained from scratch training lasted up to 30 epochs. The early stopping was done according to validation AUC with a patience of 6 epochs. For the tuned ConvNeXt-Tiny the parameters from the Optuna search were used: train the entire network from the beginning for up to 25 epochs with a patience of 8 epochs, batch size of 96 (instead of 128), label smoothing 0.2, dropout 0.33 and increased augmentation (rotations up to 15 degrees). Data augmentations consisted of random resized crop, rotation up to 10 degrees and slight adjustments of brightness and contrast. No flips were applied. All networks were trained five times each (seeds 0 to 4) on two versions of the data: the original data and a version where all files were re-saved as greyscale JPEG with quality 75 and no metadata (uniform\_q75). This results in 70 training runs which took in total 44 minutes to train on a single NVIDIA RTX PRO 6000 GPU using pytorch 2.11. cudnn was set to deterministic mode however the backward pass of the grid sampling in the augmentation is not deterministic on cuda thus results for the same seed will be very similar but not identical.

\subsection{Ensemble, calibration and operating point}

The ensemble for each data version and seed is obtained by taking the average (in probability space) of the softmax predictions of the three best AUC networks $\mathcal M$ on the calibration part for three different views $\mathcal V$ of the image (slight zoom, full image, centre crop):
\begin{equation}
  \bar p(x) = \frac{1}{|\mathcal M|\,|\mathcal V|} \sum_{m \in \mathcal M} \sum_{v \in \mathcal V}
  \operatorname{softmax}\!\big(f_m(v(x))\big)_{\text{pneumonia}} .
  \label{eq:ensemble}
\end{equation}
The ensemble was further calibrated by finding a single temperature $T$ on the calibration part $\mathcal C$~\cite{guo2017} on the logit of the mean probability:
\begin{equation}
  \tilde p = \sigma\!\big(\operatorname{logit}(\bar p)/T\big), \qquad
  \hat T = \arg\min_{T \in [0.05,\,10]} \; -\!\sum_{i \in \mathcal C}
  \big[y_i \log \tilde p_i + (1 - y_i) \log (1 - \tilde p_i)\big].
  \label{eq:temperature}
\end{equation}

Note that since label smoothing and the averaging of nine outputs tend to push $\bar p$ towards 0.5 a value of $T$ significantly smaller than 1 is expected.

The calibration error is measured by the top label ECE on 15 equally sized bins $B_1,\dots,B_{15}$ of the range $(0.5,1]$ where $c_i=\max(\tilde p_i,1-\tilde p_i)$ is the confidence:
\begin{equation}
  \mathrm{ECE} = \sum_{b=1}^{15} \frac{|B_b|}{n} \, \big| \operatorname{acc}(B_b) - \bar c(B_b) \big| .
  \label{eq:ece}
\end{equation}
It is important to consider calibration together with discrimination as good discrimination does not necessarily imply useful probabilities~\cite{vancalster2019}.

Five operating points were selected on the calibration part: 0.5, Youden’s $J$, at least 95\% sensitivity (screening), at least 90\% specificity (rule-in) and a fifth rule with a margin. Let $s_{(1)}\le\dots\le s_{(n_1)}$ be the ordered calibrated scores of the $n_1$ positives on the calibration part and let $\tau=0.95$. For the screening rule we choose $t=s_{(r)}$ where $r=\lfloor(1-\tau)n_1\rfloor+1$ is the largest threshold which will classify a fraction $\tau$ of the calibration positives. For the rule with margin we do the same but using the lower bound of the Wilson interval~\cite{wilson1927} instead of the point estimate: $t^{*}=s_{(r^{*})}$ where
\begin{equation}
  r^{*} = 1 + \max \big\{ k : L(n_1 - k,\, n_1) \ge \tau \big\}, \qquad
  L(x, n) = \frac{\hat\pi + \frac{z^2}{2n} - z \sqrt{\frac{\hat\pi (1 - \hat\pi)}{n} + \frac{z^2}{4n^2}}}{1 + z^2/n},
  \label{eq:wilson}
\end{equation}
where $\hat\pi=x/n$ and $z=1.96$. The properties of this threshold on new data can be derived from order statistics. Under the assumption that the calibration and evaluation positives are exchangeable and that there are no ties in the scores, the probability that a new positive has a score smaller than $s_{(r)}$ is exactly $r/(n_1+1)$. The number $F$ of missed positives out of $m$ evaluation positives is therefore distributed as
\begin{equation}
  F \sim \operatorname{BetaBin}(m,\; r,\; n_1 + 1 - r), \qquad
  \mathbb E\big[1 - F/m\big] = 1 - \frac{r}{n_1 + 1},
  \label{eq:betabin}
\end{equation}
which means that a threshold chosen to achieve a certain performance on the calibration part will on average be slightly underperforming on new data.

For conformal prediction least-ambiguous sets (LAC) were used conditionally on the class at $\alpha=0.05$~\cite{sadinle2019,angelopoulos2021}. For class $c$ with $n_c$ calibration images and non-conformity score $1-\tilde p_c(x)$ the cut-off $\hat q_c$ is the $\lceil (n_c+1)(1-\alpha)\rceil$-th smallest value and the set is defined as $\Gamma(x)=\{c:1-\tilde p_c(x)\le\hat q_c\}$. With exchangeable scores inside each class,
\begin{equation}
  1 - \alpha \;\le\; \Pr\big(Y \in \Gamma(X) \mid Y = c\big) \;\le\; 1 - \alpha + \frac{1}{n_c + 1},
  \label{eq:conformal}
\end{equation}
with continuous scores for the upper bound. The ensemble from seed 0 on the original files is used as the exported model.

\subsection{Statistics}

The AUC is given by the Mann–Whitney statistic between positive images $\mathcal P$ and negative images $\mathcal N$,
\begin{equation}
  \widehat{\mathrm{AUC}} = \frac{1}{|\mathcal P|\,|\mathcal N|} \sum_{i \in \mathcal P} \sum_{j \in \mathcal N}
  \Big[ \mathbf{1}(s_i > s_j) + \tfrac12 \mathbf{1}(s_i = s_j) \Big] .
  \label{eq:auc}
\end{equation}

Confidence intervals for AUC are obtained by using a bootstrap method based on percentiles which samples patients with replacement including all their images (2,000 resamples) (note that there are multiple images per patient for 39 out of the 213 evaluation patients). Confidence intervals for sensitivity and specificity are calculated using Wilson score intervals. Comparison of AUCs was done with DeLong’s test~\cite{delong1988} implemented with the midrank algorithm described in Sun and Xu~\cite{sun2014} and corrected by Holm. Note that since DeLong's variance calculation assumes independence of images this might be slightly anticonservative when a patient has more than one image.

In order to distinguish effects due to network and due to seed, the evaluation AUC $A_{ms}$ of network $m$ and seed $s$ can be written as $A_{ms}=\mu+\alpha_m+\varepsilon_{ms}$ with $\alpha_m\sim(0,\sigma^2_\alpha)$ and $\varepsilon_{ms}\sim(0,\sigma^2_\varepsilon)$. Using the mean squares from a one way anova with $S=5$ seeds we obtain
\begin{equation}
  \hat\sigma^2_\alpha = \frac{\mathrm{MS}_{\text{between}} - \mathrm{MS}_{\text{within}}}{S}, \qquad
  \hat\sigma^2_\varepsilon = \mathrm{MS}_{\text{within}}, \qquad
  \mathrm{ICC} = \frac{\hat\sigma^2_\alpha}{\hat\sigma^2_\alpha + \hat\sigma^2_\varepsilon},
  \label{eq:icc}
\end{equation}
where ICC is the proportion of variation of a single run explained by the choice of network. To measure rank correlation between two AUCs over different runs Spearman’s rho is used. Since there are five seeds of seven networks in the 35 runs of one data version Spearman’s rho over the average performance of the seven networks is also reported. Comparisons between paired values over different seeds were performed with Wilcoxon signed-rank test.

Faithfulness of the attributions was quantified as difference between insertion AUC and deletion AUC~\cite{petsiuk2018} for random map, for fixed centre weighted blob, for occlusion~\cite{zeiler2014}, for Grad-CAM~\cite{selvaraju2017}.

\subsection{Shortcut tests}

\textbf{Compression swap.} The following changes were made without retraining: 186 validation normals of quality 95 were re-saved to quality 75, 543 validation pneumonia images of quality 75 were re-saved to quality 95 and 116 evaluation normals were re-saved from quality 75 to quality 95. The effect on the prediction probability of all 70 trained networks was calculated. Let $J_q$ be the re-save operation at quality $q$, $q_0$ the quality of the image, $q_1$ the quality of the other class and $p_f$ the probability of pneumonia for a single network $f$ (centre view, no temperature). Then the swap and control effect on a set $S$ of images is defined as 
\begin{equation}
  \Delta_{\text{swap}}(f, S) = \frac{1}{|S|} \sum_{x \in S} \big[ p_f(J_{q_1} x) - p_f(x) \big], \qquad
  \Delta_{\text{ctrl}}(f, S) = \frac{1}{|S|} \sum_{x \in S} \big[ p_f(J_{q_0} x) - p_f(x) \big].
  \label{eq:swap}
\end{equation}
If the network responds to the cue then $\Delta_{\text{swap}}$ should be positive for normals re-saved to quality 75 and negative for pneumonia images re-saved to quality 95. I also computed the average absolute difference in pixels $D_R=\frac{1}{|\Omega|}\sum_{u\in\Omega}\big|R(J_{95}x)(u)-R(J_{75}x)(u)\big|$ between the two versions after a resize $R$, at full resolution and at 256 px.

\textbf{Log-odds and image size.} Because the change in probability is small for probabilities close to 0 and 1 I also performed the swap experiment on the log-odds $\ell_f(x)=z_{f,1}(x)-z_{f,0}(x)$ (difference of the two output logits) in single precision. $\Delta^{\ell}_{\text{swap}}$ is Eq. (10) with $\ell_f$ instead of $p_f$. For image size I used all 618 test images. I correlated $\ell_f$ with the logarithm of the image area and the aspect ratio $w/h$ (Spearman) for each class. Then I paired each test normal with the closest unused pneumonia image in $(\log w,\log h)$ space (with a maximum distance of 0.10 in both dimensions) similar to the confounder matched approach of Badgeley et al.~\cite{badgeley2019} and compared the AUC of each run on the matched set with the average AUC over 40 random subsets of the same size and class balance. Since a matched set only indicates association I also manipulated the shape of the 231 test normals directly by rescaling them to the median pneumonia area (1,106×728 px) keeping the aspect ratio, to the median pneumonia aspect ratio (1.51 against 1.35) or both. These were compared to the same image decoded at full resolution and preprocessed in the same way.

\textbf{Probes.} For the probes I used the 729 validation images of the swap test, each at quality 95 and 75 (one original, one re-saved), and extracted the penultimate features $h_f(x)\in\mathbb{R}^d$ for the last linear layer. The quality prediction from a single image is done using just $h_f(x)$. The quality prediction from a pair of images is done by predicting which of the two images was saved at quality 95. This is done by training on the negative and positive values of the differences $\delta(x)=h_f(J_{95}x)-h_f(J_{75}x)$ without intercept and using $\operatorname{sign}(\beta^\top\delta(x))$ as the prediction. These are $\ell_2$-regularised logistic regressions on standardised features using five fold cross validation where the two versions of an image are always in the same fold. There are also control experiments where the labels are swapped for a random half of the pairs~\cite{alain2016,hewitt2019}. I report the quantities $\cos(\bar\delta,w)$, $\cos(\bar\mu,w)$ and $\|\bar\delta\|/\|\bar\mu\|$ where $w=w_1-w_0$ is the log odds direction of the last layer, $\bar\delta$ is the average change in features from quality 95 to 75 and $\bar\mu$ is the difference between the means of the classes of $h_f$. The measure of blockiness $B(x)$ of an image is the average absolute difference over the boundaries of the $8\times 8$ JPEG blocks minus the average absolute difference within the blocks in both directions.

\textbf{Masking Experiments.} I masked either a ring of 5, 10 or 15\% of the sides or a square of the same area in the middle and evaluated the seed 0 ensembles. Note that a 10\% ring masks 36\% of the image.

\subsection{External test}

VinDr-PCXR is a collection of paediatric chest x-rays from Hanoi available on PhysioNet as DICOM images with radiologist annotations~\cite{pham2022vindr,pham2023pedicxr,pollard2026} for the test set consisting of 1,397 images of children under ten years old. I binarized the annotations into positive (pneumonia, bronchopneumonia or pleuropneumonia) and negative (only annotation “No finding”) and discarded the rest. This results in 1,077 images (170 positive) which is the same number as in the dataset of Nazim-E-Alam~\cite{nazim2026}. All 1,077 images had correct SHA-256 checksums as reported. 15.8\% of the images are positive. The DICOM images were transformed to 8 bits using the VOI LUT information, MONOCHROME1 images were inverted and windowed to the range between 0.5th and 99.5th percentile and then resized in the same way as the training images. No parameters were optimized for VinDr-PCXR, temperature and thresholds are taken from the Kermany calibration part. For calibration vs discrimination purposes I reoptimized temperature and screening threshold on a random half of VinDr-PCXR and evaluated on the other half (200 stratified splits). There are no patient ids in the dataset so the splits are done on images. AUC intervals on VinDr-PCXR are computed by resampling images.

\section{Results}

\subsection{The file format reveals the label in the training pool}

The metadata models achieved AUC 0.9997 (logistic regression) and 0.9996 (random forest) in grouped cross validation with file size and file size per pixel contributing 79\% of the random forest importance. The reason can be seen from the quantisation tables (Table 2). There are two types of files in the dataset: files with quality 88 to 95 and DPI tag and files with quality around 75 without DPI tag. Figure 1 shows the resulting difference in bytes per pixel. These two characteristics are perfectly correlated. In the training directory all normal images are of the first type and 3,718 out of 3,850 pneumonia images are of the second type. Additionally 283 pneumonia files are stored as RGB. In the test directory all normal images are of the second type and the only files of the first type are 38 pneumonia images. Thus in this case the indicator is reversed. A random forest model with additional features estimated quality and DPI tag achieved AUC 0.9999 in the pool and 0.58 in the evaluation part.

\begin{table}[ht]
\centering
\caption{File properties in different folders and classes. Quality is estimated from the luminance quantisation table.}
\label{tab:jpeg}
\small
\setlength{\tabcolsep}{4pt}
\begin{tabular}{llrrrrr}
\toprule
folder & class & images & median quality & quality $\geq$ 88 and DPI tag & bytes/pixel & median width \\
\midrule
train & normal & 1,340 & 95.2 & 1,340 & 0.254 & 1,640 \\
train & pneumonia & 3,850 & 74.7 & 132 & 0.080 & 1,168 \\
test & normal & 231 & 74.7 & 0 & 0.082 & 1,762 \\
test & pneumonia & 387 & 74.7 & 38 & 0.078 & 1,106 \\
\bottomrule
\end{tabular}
\end{table}

\begin{figure}[ht]
\centering
\includegraphics[width=\linewidth]{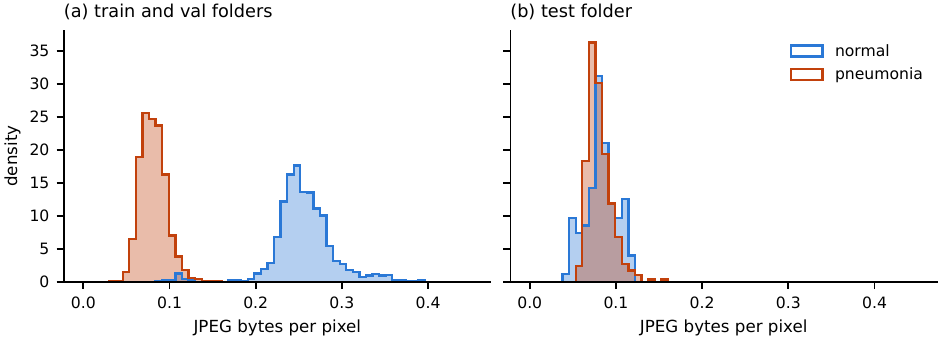}
\caption{JPEG bytes per pixel for different classes. Training and validation images show almost no overlap between the two classes while in the official test split they overlap completely.}
\label{fig:compression}
\end{figure}

The feature that transfers is the image size: median width of normal test images is 1,762 px compared to 1,106 px for pneumonia. The seven feature metadata models fitted on the pool and evaluated on the evaluation part achieve AUC 0.77 to 0.81 and on this split permutation importance indicates total file size as most important feature which in this case corresponds to number of pixels. If all files are re-saved with quality 75 then the AUC of the metadata models in the pool drops to 0.94 and in the evaluation part increases to 0.88. They then rely on size which is common in the test split.

\subsection{Networks do not rely much on the compression cue}

In theory the networks can infer the compression difference from the block and ringing. However according to the swap test they do not. If the compression cue was important then re-saving a validation normal from quality 95 to 75 should make it more likely to be pneumonia. It did increase the probability, but on average only by 0.0015 for the networks trained on the original files (largest mean for one run and one test set 0.0045) compared to 0.0002 for the control. The increase was observed in 33 out of 35 runs and was bigger than the control in 32 (Wilcoxon $p<10^{-4}$) although it is very small (Figure 2). It changed the predicted class of 0.17\% of these images on average and 2.2\% in the worst case. Changing all validation images to quality 75 has at most 0.0003 effect on the validation AUC for each of the seven networks.

Most of this is due to preprocessing. The mean absolute difference in pixels between the quality 95 and quality 75 version of the same validation normal is 1.74 grey levels at full resolution and 0.26 at 256 px even without using the reduced scale JPEG decode.

This is also reflected in the log odds. The change in probability is not due to saturation. On average changing a validation normal from quality 95 to 75 increases the log odds by 0.028 (odds ratio 1.03; largest mean for one run 0.093) compared to 0.003 for the control. The median test normal and median test pneumonia are separated by about 4.1 on this scale. For the networks retrained on re-encoded files the increase was 0.017 indicating that some of this is not due to the compression cue.

Very little of the compression cue is present in the features. At full resolution blockiness distinguishes between quality 95 and quality 75 version of all validation normals (AUC 1.00) but not after resizing to 256 px (AUC 0.52). It is not possible to distinguish between qualities from the penultimate features of a single image (AUC at most 0.52 over the 70 runs). Using both versions of an image a linear probe can distinguish quality 95 from quality 75 in 67\% of images on average (between 0.55 and 0.82 over the different runs; controls between 0.45 and 0.55) compared to 58\% for the same probe on the input pixels (Figure 3). So there is still some signal but it is less than 1\% of the distance between the means of the classes and for the five ImageNet networks it is predominantly orthogonal to the classifier (mean $\cos(\bar\delta,w)$ 0.10 to 0.25 per network) while for the two networks trained from scratch it is more parallel to the classifier (0.66 for the small CNN and 0.46 for ResNet-18) yet due to its small magnitude it has very little effect on the log odds even then. There is a rank correlation (Spearman $\rho=0.63$) between the two cosines over the 70 runs i.e. if the classifier direction correlates with the class difference so does the quality change. This type of analysis was applied by Glocker et al. to disentangle information stored in the features of a chest X-ray network from that which is used for prediction~\cite{glocker2023}.

\begin{figure}[ht]
\centering
\includegraphics[width=\linewidth]{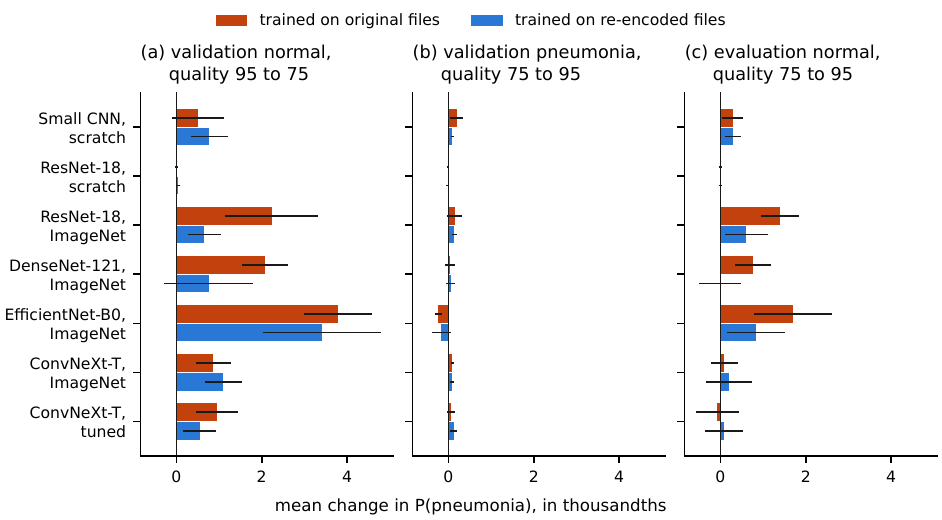}
\caption{Mean change in P(pneumonia) for re-saving images at the JPEG quality of the other class, for all networks and both training types (bars: mean over five seeds; whiskers: s.d.). The axis is in thousandths of a probability.}
\label{fig:swap}
\end{figure}

\begin{figure}[ht]
\centering
\includegraphics[width=\linewidth]{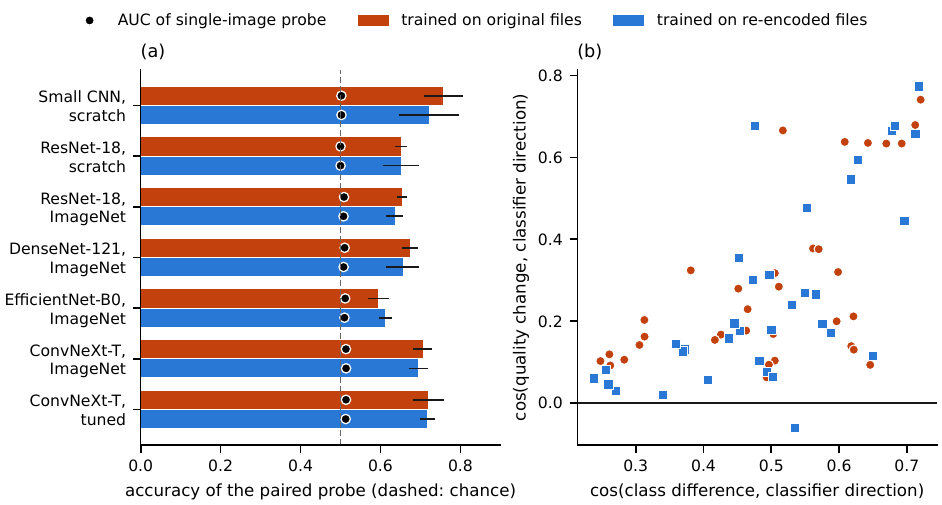}
\caption{(a) Probability of a paired linear probe on penultimate features correctly identifying the quality 95 version of validation images (bars: mean over five seeds; whiskers: s.d.; black dots: AUC of the single-image probe). (b) Cosine of angle between classifier log odds vector and mean feature change from quality 95 to 75 vs cosine of angle between classifier log odds vector and class difference for each run.}
\label{fig:probe}
\end{figure}

\subsection{Retraining on re-encoded files}

Effect of retraining on evaluation AUC is initialisation dependent (Figure 4). For the five ImageNet networks the evaluation AUC increased by 1.9 points on average after retraining (17 of 25 model-seed combinations showed an increase, Wilcoxon p=0.015, but if one considers the networks instead of seeds then all five networks show an increase on average so the two sided sign test p value is only 0.0625) while for the two networks trained from scratch it decreased by 1.2 points (0 of 10 improved, p=0.002). The validation AUC was unaffected for both groups. Based on the swap result I interpret this to be a slight difference in low level image statistics between training normals and test normals which is removed by re-encoding and not a shortcut in labels being removed. Other possibilities cannot be ruled out with these experiments.

\begin{figure}[ht]
\centering
\includegraphics[width=\linewidth]{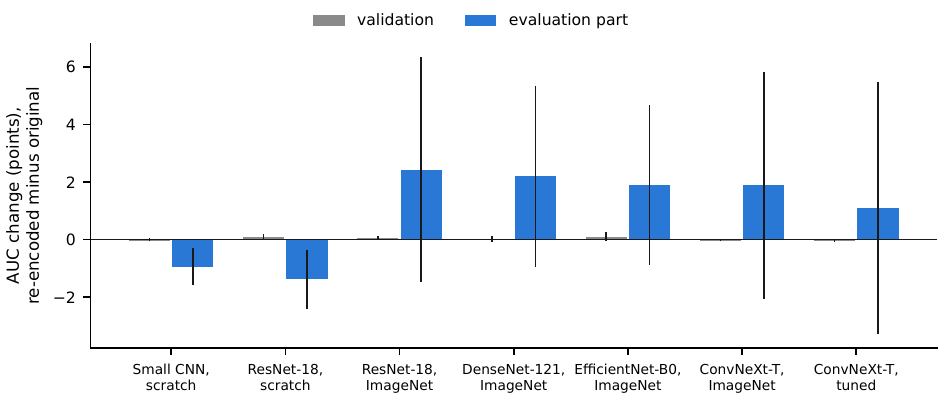}
\caption{AUC change after retraining on re-encoded files for each network (mean and s.d. for five pairs of seeds).}
\label{fig:reencode}
\end{figure}

\subsection{Validation ranks neither architectures nor seeds well}

Table 3 shows the AUC for validation and evaluation for five seeds and Figure 5 shows every single run. For validation the mean AUC for all networks over seeds is in range 0.995–0.999 and for individual seeds 0.994–0.999. For evaluation the mean AUC for the same networks is in range 0.917–0.973 and for individual seeds of one network the variation is large (from 0.917 to 0.991 for tuned ConvNeXt-Tiny). The variation of AUC over seeds for one network (on average 0.022) on the original files is bigger than the variation of mean AUC over seven networks (0.019). The analysis of Eq. (9) shows that the contribution of architecture to the variance of evaluation AUC for one seed on the original files is estimated to be 28\% ($F_{6,28}=2.98$, p=0.022; $\hat\sigma_\alpha=0.015$ vs. $\hat\sigma_\varepsilon=0.024$) and 8\% on the re-encoded files ($F_{6,28}=1.43$, p=0.24). Ranking of networks based on one seed per network for such small differences is mostly noise (see Table 3).

The rank correlation between validation and evaluation AUC for seven networks on the original files was not significant for any seed (range from -0.39 to 0.29) and for mean over seeds it was 0.29 (p=0.54). For re-encoded files the rank correlation was from 0.07 to 0.86 (only for seed 3 significant, p=0.014) and for mean over seeds it was 0.74 (p=0.058). So validation is not completely irrelevant but for seven networks it is not very informative. For all 22 models (including classical ones) it is 0.53 (p=0.01) but this is due to weak classical models at the bottom of both scales.

\begin{table}[ht]
\centering
\caption{Mean ± s.d. of validation and evaluation-part AUC over five seeds (centre view only).}
\label{tab:models}
\small
\begin{tabular}{lcccc}
\toprule
 & \multicolumn{2}{c}{original files} & \multicolumn{2}{c}{re-encoded at quality 75} \\
network & validation & evaluation & validation & evaluation \\
\midrule
Small CNN, from scratch & 0.997 & 0.973 $\pm$ 0.008 & 0.997 & 0.963 $\pm$ 0.011 \\
ResNet-18, from scratch & 0.997 & 0.957 $\pm$ 0.009 & 0.998 & 0.943 $\pm$ 0.016 \\
ResNet-18, ImageNet & 0.997 & 0.936 $\pm$ 0.026 & 0.998 & 0.961 $\pm$ 0.016 \\
DenseNet-121, ImageNet & 0.998 & 0.932 $\pm$ 0.027 & 0.998 & 0.954 $\pm$ 0.022 \\
EfficientNet-B0, ImageNet & 0.995 & 0.917 $\pm$ 0.031 & 0.997 & 0.936 $\pm$ 0.040 \\
ConvNeXt-Tiny, ImageNet & 0.999 & 0.946 $\pm$ 0.025 & 0.998 & 0.965 $\pm$ 0.023 \\
ConvNeXt-Tiny, Optuna-tuned & 0.999 & 0.957 $\pm$ 0.031 & 0.998 & 0.968 $\pm$ 0.019 \\
\midrule
Ensemble of 3, three views & 0.998 & 0.985 $\pm$ 0.004 & 0.998 & 0.988 $\pm$ 0.005 \\
\midrule
DenseNet-121 features + linear SVM & 0.995 & 0.943 & 0.995 & 0.944 \\
Random forest, hand-crafted features & 0.993 & 0.935 & 0.993 & 0.939 \\
\bottomrule
\end{tabular}
\end{table}

\begin{figure}[ht]
\centering
\includegraphics[width=\linewidth]{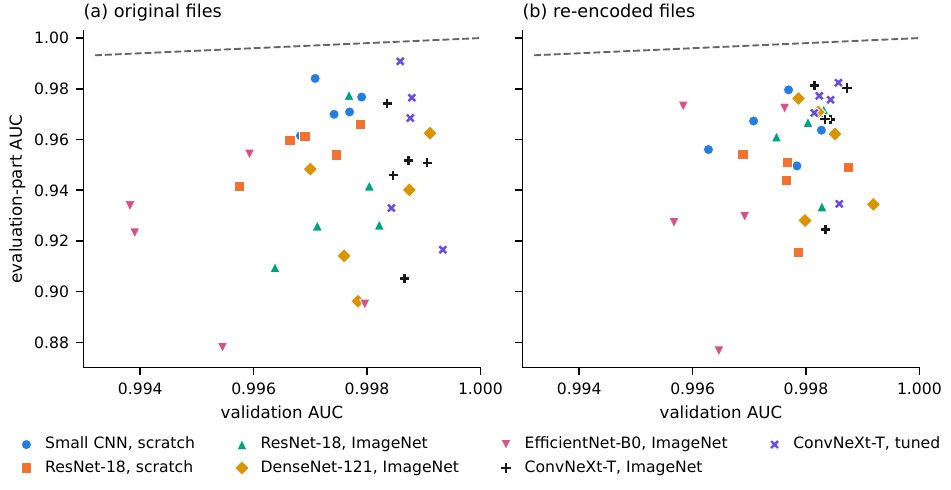}
\caption{Validation against evaluation-part AUC for all networks and seeds. The dashed line is equality. The two axes have different scales: the validation AUCs span about half a point, the evaluation AUCs more than ten.}
\label{fig:valtest}
\end{figure}

Almost all networks show almost 1 sensitivity and significantly reduced specificity at threshold 0.5 on original files (specificity between 0.67 and 0.82 average over seeds). Since the data set contains 74\% pneumonia and the test set is 62\% this tends to bias the normal test pictures towards the pneumonia class. Another possible reason could be lack of compression information however this seems unlikely according to Section 4.2.

\subsection{The ensemble}

Ensembling largely eliminates the effect of the seed. The AUC for five seeds on the original files was 0.985±0.004 and on the re-encoded files 0.988±0.005 (the three networks selected on the calibration part varied with the seed). On the original files the evaluation AUC of the seed-0 ensemble (tuned ConvNeXt-Tiny, ResNet-18 from scratch and small CNN) was 0.986 (patient bootstrap 95\% CI 0.972 to 0.996) and the patient level AUC (maximum probability across images of a patient) was 0.987. Figure 6 shows its ROC and precision-recall curves. Following Holm correction this AUC was significantly better than four of the seven seed-0 networks and not significantly different from the ImageNet ResNet-18, the tuned ConvNeXt-Tiny or the un-tuned ConvNeXt-Tiny. The expected calibration error could be reduced from 0.159 to 0.029 using temperature scaling with $T=0.36$.

\begin{figure}[ht]
\centering
\includegraphics[width=\linewidth]{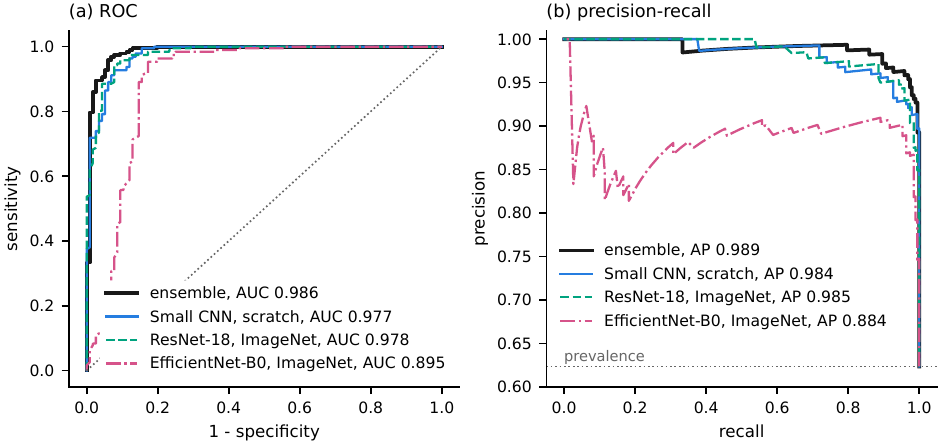}
\caption{ROC and precision recall curves for the seed-0 ensemble on the 308 image evaluation part compared to three individual seed-0 networks.}
\label{fig:roc}
\end{figure}

\subsection{Thresholds based on 310 images}

Table 4 gives the performance of the seed-0 ensemble on both halves of the test set for all possible thresholds. The screening threshold achieved the desired value on the calibration part (95.4\%) but not on the evaluation part (94.3\%, 11 missed cases). Of the ten ensembles (two data versions and five seeds) the target was reached on the evaluation part 3 times. The margin method achieved the target 10 times out of 10 with an average of 4.2 missed cases compared to 12.7, but with an average penalty of 5 to 7 points in specificity. Achieving the target without margin on a few hundred images is essentially a coin flip for the next few hundred.

This is illustrated by Eq. (6): for $n_1=195$ calibration positives the cut-offs for the screening and margin methods are respectively the 10th lowest and 4th lowest positive scores ($r=10$, $r^{*}=4$). For $m=192$ evaluation positives the simple method would have expected sensitivity 186/196=0.949 and would achieve the 95\% target with probability 0.51 while the margin method would have expected sensitivity 0.980 and would achieve the target with probability 0.96. The expected number of missed cases would be 9.8 and 3.9 compared to the observed 12.7 and 4.2. Note that since all ten ensembles use the same evaluation images and often also the same networks they are not ten independent samples so 3 of 10 is not very convincing evidence against the 0.51.

\begin{table}[ht]
\centering
\caption{Performance of the seed-0 ensemble for various thresholds determined on the calibration part and evaluated on the evaluation part.}
\label{tab:thresholds}
\small
\setlength{\tabcolsep}{4pt}
\begin{tabular}{>{\raggedright\arraybackslash}p{3.6cm}rrccrr}
\toprule
rule & threshold & cal.\ sens. & eval.\ sens.\ (95\% CI) & eval.\ spec.\ (95\% CI) & FN & FP \\
\midrule
0.5 cut-off & 0.500 & 0.969 & 0.958 (0.920--0.979) & 0.931 (0.870--0.965) & 8 & 8 \\
Youden's $J$ & 0.762 & 0.949 & 0.917 (0.869--0.948) & 0.948 (0.892--0.976) & 16 & 6 \\
Screening, sens.\ $\geq$ 0.95 & 0.708 & 0.954 & 0.943 (0.900--0.968) & 0.940 (0.881--0.970) & 11 & 7 \\
Screening with margin (Wilson lower bound $\geq$ 0.95) & 0.429 & 0.985 & 0.974 (0.940--0.989) & 0.922 (0.859--0.959) & 5 & 9 \\
Rule-in, spec.\ $\geq$ 0.90 & 0.423 & 0.985 & 0.974 (0.940--0.989) & 0.922 (0.859--0.959) & 5 & 9 \\
\bottomrule
\end{tabular}
\end{table}

The class conditional conformal prediction sets when calibrated on the calibration part included 96.4\% of the evaluation images (98.3\% of normal and 95.3\% of pneumonia images). When calibrated on the validation set they included 83.8\% of all images and only 58.6\% of normal images. This is well below the theoretical lower bound of $1-\alpha=0.95$ given by Eq. (7) which applies if calibration and test images of a particular class are exchangeable and thus indicates that there is a difference between the distribution of normal images in validation and test sets.

\subsection{Border against centre}

It is very straightforward to interpret the drop in AUC when the border of the images is hidden as being due to the border. The counter example is to hide the corresponding part in the centre. In both cases (Figure 7) there is a difference. For the seed-0 ensemble on the original files when a 10\% border band (36\% of the image) was hidden the result was 0.978 and when the same part in the centre was hidden the result was 0.836. Similarly for 15\% (51\% of the image) the results were 0.950 and 0.782. This shows that the model on the original files is much more dependent on the centre of the image than on the borders. For the re-encoded ensemble it is not so clear cut. For 5 and 10\% the centre is more important but for 15\% the loss in performance for hiding the border (0.918) is slightly higher than for hiding the centre (0.930).

\begin{figure}[ht]
\centering
\includegraphics[width=0.7\linewidth]{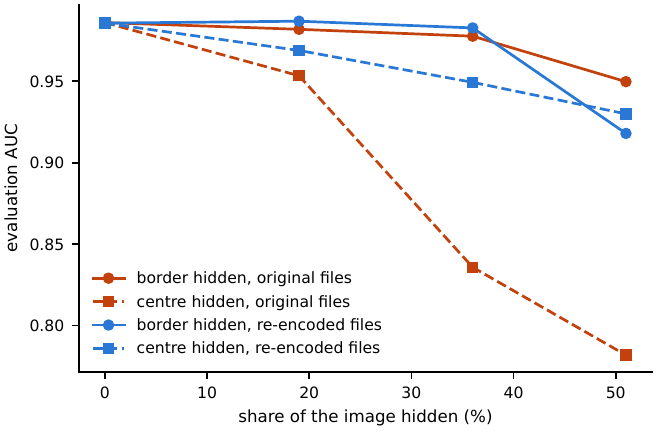}
\caption{AUC for evaluation where a middle square or outer band of the same area is masked out. Seed-0 ensembles on both versions of the data.}
\label{fig:mask}
\end{figure}

\subsection{Image size marks a difficult subset of normal images}

All 70 runs had higher log odds for smaller images in the normal category of the test set (average Spearman $\rho$ with log image area $-0.55$ ranging from $-0.75$ to $-0.37$) and slightly higher for wider images ($\rho$ 0.39) and weak positive or negative correlation in the pneumonia category (Figure 8). There was a match for 83 of the 231 test normals based on size. Cross validated on the test set a logistic regression using the three geometric features gave an AUC of 0.952 on all 618 images and 0.587 on the matched set showing that most of the effect of size was eliminated. All 70 runs performed worse on the matched set with mean AUC of 0.860 compared to 0.942 on random sets of the same size from the original images and 0.881 compared to 0.955 on the re-encoded images (Wilcoxon $p=5.8\times10^{-11}$ in both cases).

Resizing a normal test image to the size of a pneumonia image reduced the log odds by 0.13 on average (30 of 35 runs; 32 of 35 after re-encoding) which is the reverse of what would be expected if size was being used and resizing to the pneumonia aspect ratio had an effect of 0.005 on the log odds. Networks are not using the size of the image. There is a subgroup of normal images which are more similar to pneumonia images for all networks (the hidden stratification of Oakden-Rayner et al.~\cite{oakdenrayner2020}) based on size. It is impossible to know what this subgroup is (e.g. younger children, other machine, other protocol) as there is no such information in the images. Some of the AUC is due to large normal images which are easy for all networks and the networks are definitely less accurate on normals which are similar in size to the pneumonia images.

\begin{figure}[ht]
\centering
\includegraphics[width=\linewidth]{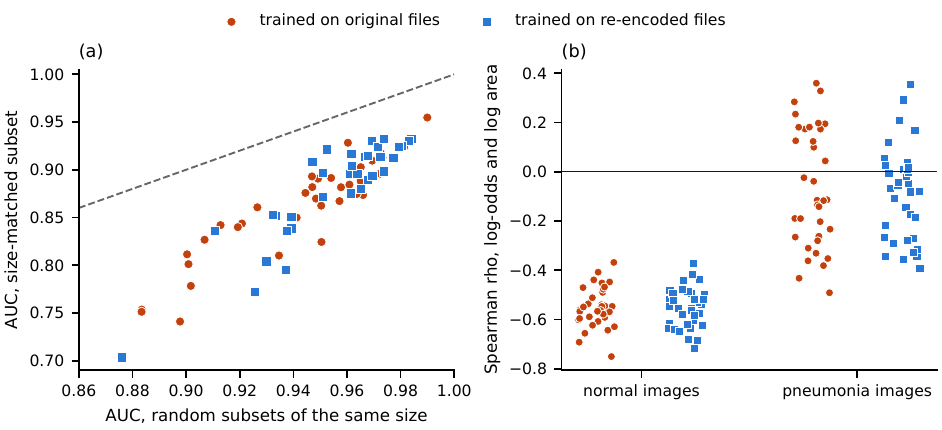}
\caption{(a) Comparison of AUC of all runs on the test set of equal size (83 normal and 83 pneumonia images) to the average AUC on random sets of the same size (dashed line indicates equality). (b) Spearman correlation of log-odds and log area of the images for each class of the test set (one point per run).}
\label{fig:size}
\end{figure}

\subsection{External test on VinDr-PCXR}

The performance of the ensemble dropped from AUC 0.986 on the Kermany test set to 0.722 (95\% CI 0.677 to 0.766) on VinDr-PCXR (Table 5). The ten ensembles had AUC between 0.721 and 0.726 on the original files and between 0.720 and 0.751 on the re-encoded files. This is consistent with the result of 0.742 for a DenseNet ensemble trained on Kermany and tested on VinDr-PCXR by Nazim-E-Alam~\cite{nazim2026}.

The calibration is much worse than the ranking. The average predicted probability of pneumonia was 0.008, the expected calibration error 0.153 and using the threshold from the calibration part (0.708) only 1 of the 170 positive images were detected. Refitting the temperature on half of VinDr-PCXR improved the calibration (temperature 2.11 vs. 0.36 on Kermany, expected calibration error 0.045 on the other half) but not the discrimination. Using a threshold refitted for 95\% sensitivity gave 93.8\% sensitivity at 20.7\% specificity on the other half and for 80\% sensitivity 79.8\% at 47.1\% (averaged over 200 splits).

\textbf{The Kermany test split did not rank models for VinDr-PCXR.} For the 35 runs on the original files there is a negative correlation between evaluation part AUC and VinDr-PCXR AUC (Spearman $\rho=-0.45$, p=0.007; see Figure 9) while for re-encoded files there is none ($\rho=0.07$, p=0.70). Note that this correlation has to be interpreted carefully. First, the 35 runs consist of five seeds for seven different networks which are therefore not fully independent. Second, if considering only the seven mean values for all networks then the correlation is -0.50 with p=0.25. This is mainly due to differences between two subgroups of networks. For the original files, the two networks trained from scratch have on average a larger internal AUC (0.965 vs. 0.938 for ImageNet networks) but smaller external AUC (0.672 vs. 0.716). Within these subgroups there is no significant correlation (ImageNet: $\rho=-0.29$, p=0.16; from scratch: $\rho=0.53$, p=0.12). For the re-encoded files the external performances of the two subgroups are equal (both 0.705). Neither for the original nor for the re-encoded files can the internal AUC predict which of the networks will perform better externally and the ensembles selected according to their calibration part include at least one of the two networks trained from scratch in eight out of ten cases. Two individual ImageNet networks (ResNet-18 and DenseNet-121) achieved an average AUC of 0.736 on five seeds each which is marginally above any ensemble trained on the original files. Re-encoding the training data did not change the external performance significantly (average change +0.002, 18 out of 35 pairs improved; Wilcoxon p=0.95).

This finding holds regardless of the method used to convert the DICOMs into 8-bit images. Other choices for percentiles (e.g., 2nd to 98th), ignoring the VOI LUT or simple min-max scaling resulted in external performances between 0.665 and 0.726 for the ensemble trained on the original files and between 0.677 and 0.746 for the ensemble trained on re-encoded files.

\begin{table}[ht]
\centering
\caption{Performance of seed-0 ensembles tested on VinDr-PCXR dataset (1,077 images including 170 positives) using the temperature and screening threshold fitted on the Kermany calibration part.}
\label{tab:external}
\small
\begin{tabular}{lrrrrr}
\toprule
trained on & Kermany AUC & VinDr AUC (95\% CI) & sensitivity & specificity & mean $p$ \\
\midrule
original files & 0.986 & 0.722 (0.677--0.766) & 0.006 & 1.000 & 0.008 \\
re-encoded at q75 & 0.986 & 0.742 (0.698--0.782) & 0.000 & 1.000 & 0.024 \\
\bottomrule
\end{tabular}
\end{table}

\begin{figure}[ht]
\centering
\includegraphics[width=\linewidth]{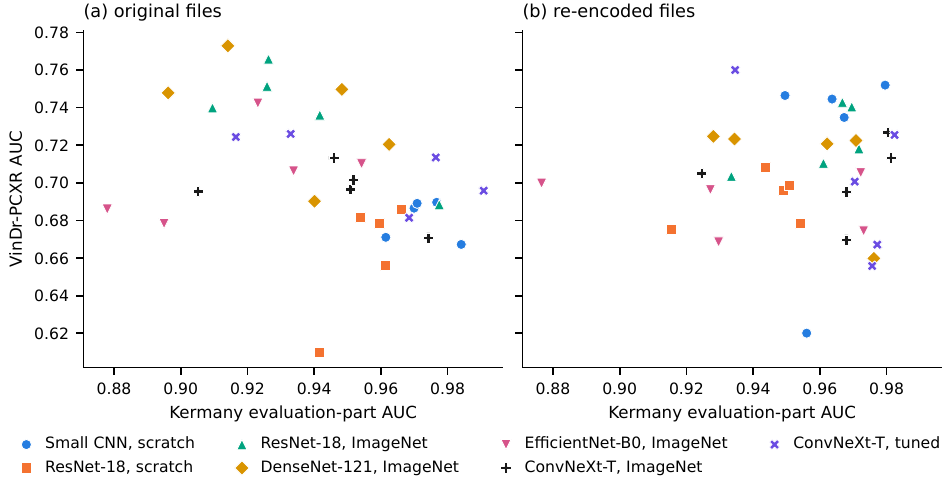}
\caption{Kermany evaluation-part AUC vs VinDr-PCXR AUC for all 70 runs, by the version of the training files.}
\label{fig:external}
\end{figure}

\subsection{Other results}

\textbf{Robustness.} Seed-0 ensembles had AUC above 0.96 for JPEG quality down to 8, rotation, occlusion boxes, contrast loss and blurring. For gaussian noise there was a difference between the two ensembles - at a standard deviation of 35 grey levels the original ensemble had an AUC of 0.93 while the re-encoded ensemble (DenseNet-121, ConvNeXt-Tiny and the small CNN) dropped to 0.50. So network choice in an ensemble does have an effect on robustness although not on the AUC.

\textbf{Explanations.} Occlusion was the only explanation method which performed significantly better than the control methods (insertion-deletion 0.171) on 40 evaluation images. Grad-CAM averaged across the three models gave an insertion-deletion score of 0.046 which was just slightly higher than a static blob in the middle (0.032) or a random map (0.011). Figure 10 gives occlusion maps for seven evaluation images. These were chosen randomly from each group at the screening threshold (one false alarm, one missed case, three true positives and two true negatives) to show both types of error. It is easy to read the heat in the mediastinum/heart area as not clinically relevant but this requires expert interpretation since in young children pneumonia may be near the hila.

\begin{figure}[ht]
\centering
\includegraphics[width=\linewidth]{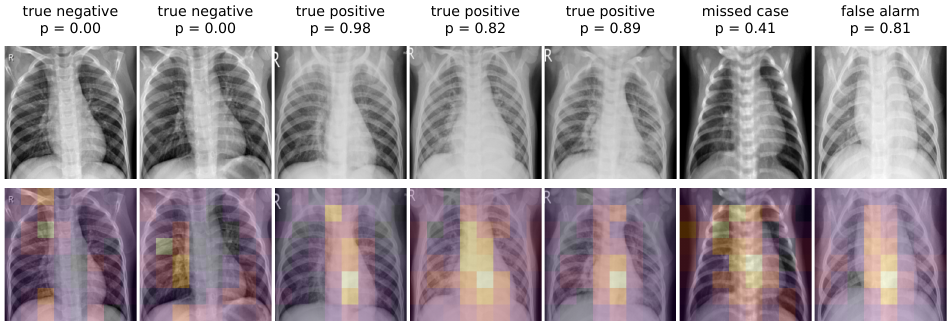}
\caption{Seven evaluation images selected at random from each group (top) and occlusion maps for the seed-0 ensemble (bottom). Each of 64 patches was replaced in turn by the mean of the image. Brighter indicates greater reduction in probability of the predicted class; the colour scale is set separately for each image. X-rays from Kermany et al.~\cite{kermany2018data}, CC BY 4.0.}
\label{fig:occlusion}
\end{figure}

\textbf{Distillation.} A small CNN distilled from the seed-0 ensemble achieved an AUC of 0.974 compared with 0.977 for the same model trained on hard labels. There was no benefit from distillation in this case. Again the seed distribution plays a role here - EfficientNet-B0 trained on hard labels varies from 0.878 to 0.954 for five different seeds so comparing a student with a single poor seed of its base model will give a large apparent improvement.

\textbf{Ablation.} In an earlier ablation using ResNet-18 (three seeds, 8 epochs, evaluated on the validation set), class weights raised normal-class recall by 1.7 points (95\% CI 0.8 to 2.6), and geometric and photometric augmentation lowered it by 2.7 points (1.4 to 4.3). None of these changes moved AUC significantly. I did not repeat the ablation with five seeds.

\textbf{Patient leakage.} A frozen ImageNet ResNet-18 probe cross-validated on the pool gave AUC 0.9954 with images split at random and 0.9951 with images grouped by patient. On this dataset leakage between images of one patient barely changes the number, which is not a reason to skip grouping on another dataset.

\section{Discussion}

The metadata audit and the network experiments tell different stories, and the difference is the main finding of this paper. A metadata model separates the training classes almost perfectly through JPEG quality. The networks are handed the same files and learn almost nothing from that cue, because the resize to 256 px removes nearly all of it. A shortcut found by a metadata baseline is a warning, not a diagnosis; the next step is to test whether the model actually responds to it, and the swap test is cheap enough to run on any image dataset.

That leaves the saturated validation set unexplained. Validation AUC stays at 0.995 to 0.999 after re-encoding, for every network, and ranks them only weakly, while the test split separates them by several points. The obvious remaining difference is that validation images come from the same folder, and probably the same collection period and labelling pass, as the training images, and the test folder does not. I cannot test that with the files available. What I can say is that on the original files a model chosen by validation AUC is chosen close to at random, and that on the re-encoded files the agreement is weak, and that a single training run per model is not enough to rank models either.

The test split also still differs by image size between classes. The networks do not use size as a cue, but they all do worse on normal images that match the pneumonia images in size, so the internal AUC of 0.986 is partly carried by an easier subgroup. The two findings about compression and size have the same shape: a property of the files that separates the classes, which a metadata model would flag, and which the swap or geometry test shows the networks do not respond to. Only the matched evaluation shows that the second one still matters. The external test shows how little the internal number says about another hospital: 0.722 on VinDr-PCXR, close to what Nazim-E-Alam found with a different model~\cite{nazim2026}. More worrying for anyone choosing a model on this benchmark, the internal test split gave no useful guidance about the external one. On the original files the networks trained from scratch looked better than the ImageNet networks internally and were worse outside, and choosing ensemble members on the calibration part put at least one of them in all five ensembles on the original files (eight of the ten overall). After re-encoding, the external gap was gone. With seven networks I cannot say whether the reversal is a general pattern, only that the internal ranking could not be relied on. This is what D’Amour et al. call underspecification: a training pipeline that returns many models of equal in-distribution quality, which then behave differently once the data shift~\cite{damour2022}. Calibration fails separately and more completely: the model’s probabilities were so low on VinDr-PCXR that a threshold carried over from Kermany missed all but one case, and even after local recalibration the ranking was too weak for screening.

Five practical changes follow from this work:

\begin{itemize}
\item Run a metadata-only model on every split, and when it finds a cue, change that cue in single images and measure the trained model’s response before blaming it; a matched subset alone cannot tell a cue the model uses from a marker of a harder subgroup.
\item Train every model with several seeds before comparing architectures.
\item When validation saturates, rank models on a held-out part of the target distribution, and keep a second part for the final numbers.
\item Choose screening thresholds so that the lower bound of the sensitivity interval, not the point estimate, meets the target.
\item Do not take model rankings from an internal test split to a new site; check them on external data, and expect to recalibrate and re-threshold there.
\end{itemize}

\subsection*{Limitations}

Training images come from one hospital and one age group. The external test uses one other hospital and a binary label rule that I chose; VinDr-PCXR has no patient identifiers, so its intervals resample images. Only seven architectures were compared, too few to settle how internal and external rankings relate. Children in VinDr-PCXR are younger than ten while Kermany’s are one to five, so age and disease spectrum differ along with the scanner and the export. The Kermany test split is 62\% pneumonia, far above what a clinic would see, so predictive values do not transfer. Five seeds give a rough picture of seed variance, not a precise one. The calibration and evaluation parts are about 300 images each, which limits every interval in Table 4, and the evaluation part was used for several diagnostic experiments, not only for the final numbers. The swap test covers quality 75 and 95 only. The probes are linear, so a non-linear read-out of the quality is not excluded, although the final layer of every network is linear too. Kermany’s files have no age, sex or device information, so the subgroup marked by image size cannot be named. The threshold model of Eq. (6) assumes that calibration and evaluation positives are exchangeable; both come from one test folder split by patient, which makes that plausible but not certain. An earlier label-noise check flagged 10 test images as possibly mislabelled; I kept the original labels because I am not qualified to relabel radiographs.

\section{Conclusion}

The ensemble performs well on this test split, achieving an AUC of 0.986 for the exported model and 0.985 over five seeds. The file-format shortcut in the training data is real, but the networks hardly use it, so it is not the reason why the validation scores were saturated. Image size is not used as a cue either, but it marks a harder group of normal images. Larger problems are a validation set that barely ranks models, seed-to-seed variation as large as the differences between architectures, and screening thresholds that miss their target unless chosen with a margin. On paediatric X-rays from Vietnam the same ensemble reaches AUC 0.722, its threshold finds almost no cases, and a better score on the Kermany test did not mean a better score there. An internal AUC near 0.99 on this benchmark is not evidence that a model will work, or even which model will work best, anywhere else.

\section*{Statements}

\paragraph{Data availability.} The images are from Kermany et al.~\cite{kermany2018data}, Mendeley Data version 3, doi:10.17632/rscbjbr9sj.3, under CC BY 4.0. Except for sample images in the demo, figures and notebooks they are not shared with this work. VinDr-PCXR is available from PhysioNet (doi:10.13026/k8qc-na36) to credentialed users under the PhysioNet Restricted Health Data License; no VinDr-PCXR images or derived pixel data are shared, only aggregate results.

{\raggedright
\paragraph{Code availability.} The code is available at \url{https://github.com/Muhammad-Elias-Muhammadi/pneumonia-xray-shortcut-audit} and the model at \url{https://huggingface.co/perceptrons-lab/Pneumonia-Xray-ensemble}. The repository contains the analysis package, the training script for all 70 runs, ten notebooks with their outputs (data audit, splits and metadata, classical models, training results, ensemble and thresholds, shortcut tests, robustness and explanations, external test, export, extra checks) and the result files behind the tables.
\par}

\paragraph{Ethics.} This study used only existing, de-identified public datasets, and no new patient data were collected.

\paragraph{Competing interests.} None.

\paragraph{Funding.} None.

\end{document}